\documentclass{article}

\usepackage{CJKutf8}
\usepackage{longcat_style}
\usepackage{adjustbox}
\usepackage[utf8]{inputenc} %
\usepackage[T1]{fontenc}    %
\usepackage{newunicodechar}
\usepackage{hyperref}       %
\usepackage{xcolor}
\usepackage[normalem]{ulem} %
\hypersetup{
    colorlinks=true,      %
    linkcolor=blue,      %
    urlcolor=blue,       %
    citecolor=blue,      %
    linkbordercolor=blue, %
    urlbordercolor=blue,
    citebordercolor=blue,
    pdfborderstyle={/S/U/W 1}, %
}
\usepackage{float}
\usepackage{url}            %
\usepackage{booktabs}       %
\usepackage{amsfonts}       %
\usepackage{nicefrac}       %
\usepackage{microtype}      %
\usepackage{lipsum}		%
\usepackage{graphicx}
\usepackage{natbib}
\usepackage{doi}
\usepackage{amsmath}
\usepackage{amssymb} %
\usepackage{xspace}
\usepackage{enumitem}
\usepackage{multirow}
\usepackage{subcaption} 
\usepackage{makecell}
\usepackage{hyperref, cleveref}
\usepackage{pifont}
\usepackage[inkscapelatex=false]{svg}
\usepackage{caption}
\usepackage{mathtools}
\usepackage{algorithm,algpseudocode}
\DeclareCaptionLabelSeparator{pipe}{ | }
\usepackage{tcolorbox}
\newtcolorbox{coloredquote}[1][]{
    colback=green!5!white,  
    colframe=green!70!black, 
    boxrule=2pt,
    arc=7pt,
    left=6pt,
    right=6pt,
    top=4pt,
    bottom=4pt,
    title=#1
}

\mathchardef\mhyphen="2D

\def\ttsname{LongCat-AudioDiT2}
\def\ttsold{LongCat-AudioDiT}
\def\eop{\texttt{<EOP>}}

\title{\ttsname{}: Unified Post-Training for Autoregressive and Non-Autoregressive Diffusion TTS}

\author{
\begin{tabular}{c}
Meituan LongCat Team
\end{tabular}\\
\texttt{longcat-team@meituan.com} \\
}

\renewcommand{\headeright}{\raisebox{-0.2\height}{\includegraphics[height=1.8em]{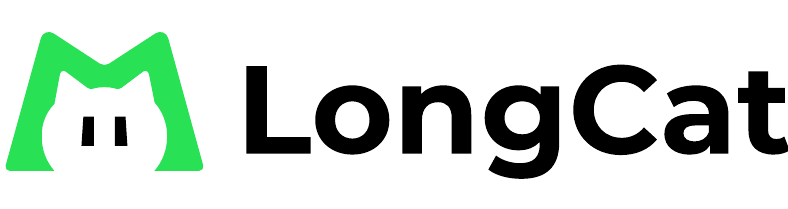}}}
\renewcommand{\shorttitle}{\ttsname{}}

\begin{document}
\maketitle
\setcounter{footnote}{0}

\begin{abstract}
Post-training for diffusion-based text-to-speech (TTS) relies on reinforcement learning (RL) and few-step distillation.
However, existing literature largely investigates these components in isolation, lacking a cohesive post-training paradigm.
To bridge this gap, we present a fully unsupervised, unified post-training framework applicable to both autoregressive (AR) and non-autoregressive (NAR) diffusion TTS.
Initially, we extend the NAR \ttsold{} to an AR variant utilizing block-wise flow matching.
We then introduce a diffusion-tailored RL algorithm to enhance generation capabilities, followed by Distribution Matching Distillation (DMD) to distill the model into a few-step generator for rapid inference.
To ensure training stability, we design architecture-specific strategies, notably employing a Self-Forcing mechanism to mitigate the exposure bias inherent in AR diffusion TTS.
Furthermore, we leverage Low-Rank Adaptation to enable parameter-efficient post-training, achieving performance on par with full-parameter fine-tuning at a fraction of the parameter cost.
Extensive evaluations indicate that incorporating simple reward functions significantly improves model robustness and speech quality, while distillation yields a 7$\times$ to 20$\times$ speedup.
Crucially, integrating RL mitigates the performance degradation typically associated with distillation, with the entire pipeline requiring no supervised data.
Finally, our ablation shows that reinforcing the teacher before distillation yields larger gains than adding RL to student distillation, suggesting that teacher quality is the main factor limiting few-step student performance in our setting.
The model weights, training code, and inference code will be publicly released.\\
\textbf{GitHub}: \url{https://github.com/meituan-longcat/LongCat-AudioDiT2}\\
\textbf{HuggingFace}:\\
\url{https://huggingface.co/meituan-longcat/LongCat-AudioDiT2-NAR-3.5B}\\
\url{https://huggingface.co/meituan-longcat/LongCat-AudioDiT2-AR-2.5B}
\end{abstract}

\section{Introduction}

Recent text-to-speech (TTS) models widely adopt post-training to further boost performance following the initial pretraining phase~\citep{anastassiou2024seed, du2025cosyvoice3, hu2026qwen3tts, zhou2026voxcpm2}.
For discrete autoregressive (AR) TTS models, established reinforcement learning (RL) algorithms, such as direct preference optimization (DPO)~\citep{rafailov2023dpo} and group relative policy optimization (GRPO)~\citep{shao2024deepseekmath}, can be seamlessly migrated to the speech domain~\citep{anastassiou2024seed, du2025cosyvoice3}.
For diffusion-based TTS models, however, these algorithms remain immature, and a general, effective post-training procedure has yet to be established.
Existing post-training methods for diffusion-based TTS predominantly focus on two separate aspects: few-step distillation and reinforcement learning.
Specifically, few-step distillation aims to improve the inference efficiency of the TTS model~\citep{huang2022prodiff, wang2026intmeanflow, lin2026dsflow}, whereas RL is utilized to enhance the generation quality of the pretrained model~\citep{sun2025f5r}.
However, not only is the literature in this area relatively scarce, but most previous works also explore these two aspects in isolation.
This occurs despite recent findings in visual generation suggesting significant advantages of jointly optimizing distillation and RL~\citep{jiang2025dmdr, dong2026gdmd}.
Moreover, several autoregressive diffusion models have recently emerged within the audio generation domain~\citep{benita2024diffar, li2024jen, liu2024ardit, jia2025ditar, jiang2025diffrhythm2}.
These models, driven by block-wise diffusion~\citep{arriola2025blockdiff}, inherently demonstrate the combined advantages of both AR and non-autoregressive (NAR) architectures.
Nevertheless, post-training methods for such hybrid models remain underexplored, even though few-step distillation is a critical prerequisite for AR diffusion TTS to achieve real-time synthesis~\citep{liu2024ardit}.
These collective observations underscore the necessity for a unified post-training solution applicable to both NAR and AR diffusion TTS models.

\begin{figure}[t]
\centering
\setlength{\belowcaptionskip}{-.5cm}
\includegraphics[width=\columnwidth]{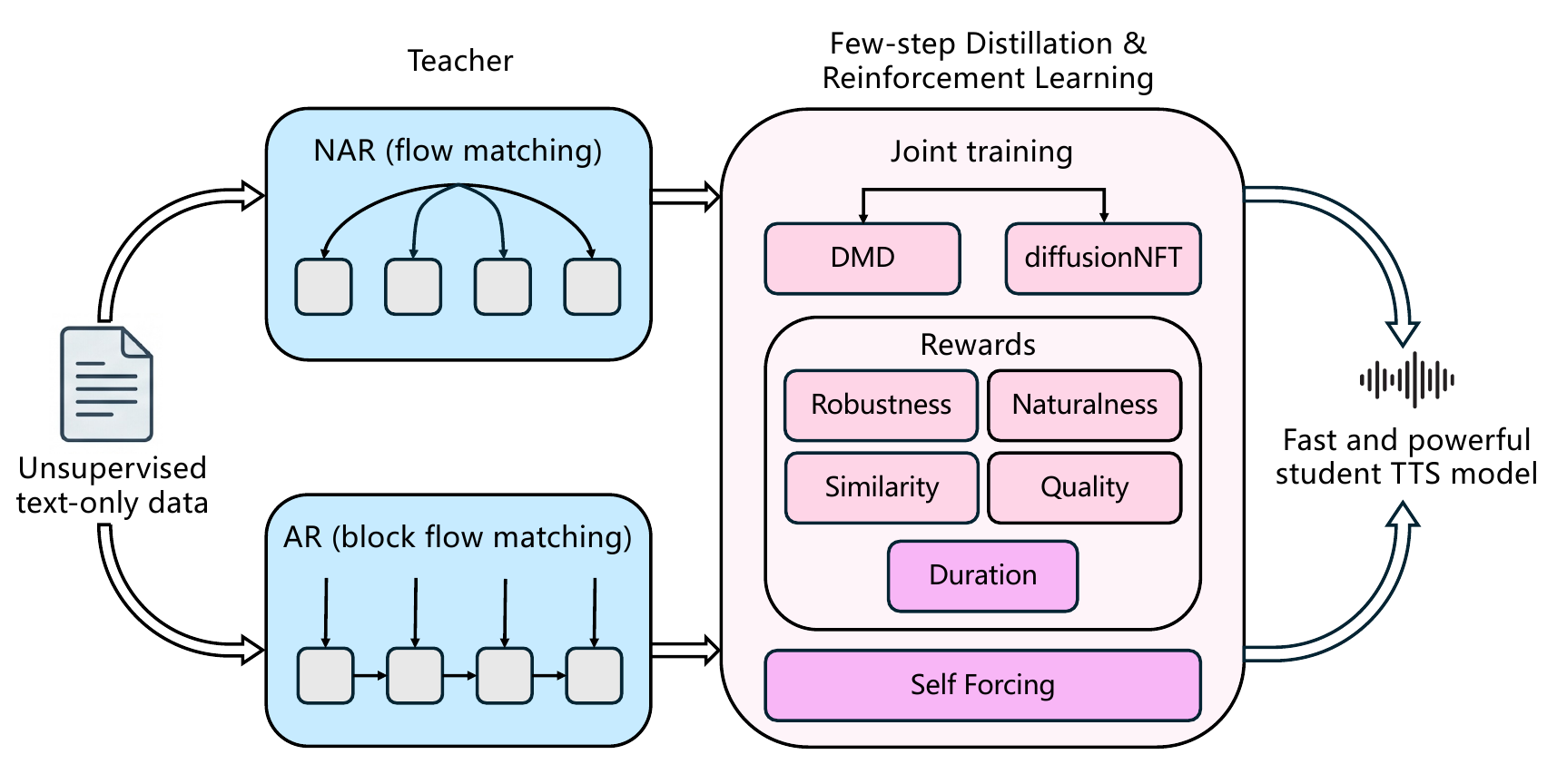}
\caption{Overview of \ttsname{} featuring a unified post-training framework applicable to both NAR and AR diffusion-based TTS models.
Our method applies DMD and diffusionNFT concurrently to a pretrained teacher model for simultaneous few-step distillation and reinforcement learning, ultimately yielding a fast and powerful student TTS model.
Here, purple modules denote components specific to the AR architecture.}
\label{figure:overview}
\end{figure}

In this paper, we present \ttsname{}, a series of diffusion-based TTS models trained under a unified post-training framework.
Our primary goal is to develop fully unsupervised post-training methodologies for both NAR and AR diffusion TTS.
To this end, we adopt \ttsold{}, a non-autoregressive diffusion TTS model that achieves state-of-the-art (SOTA) performance, serving as our NAR TTS backbone.
Autoregressive block-wise diffusion~\citep{liu2024ardit} is then adapted to extend \ttsold{} into its AR variant.
Fig.~\ref{figure:overview} illustrates a comprehensive overview of the proposed post-training framework.
Specifically, we incorporate distribution matching distillation (DMD)~\citep{yin2024dmd, yin2024dmd2} as the few-step distillation algorithm and diffusionNFT~\citep{zheng2025diffusionnft} as the chosen RL algorithm.
Notably, the proposed framework extends beyond a naive, direct application of these two algorithms to the TTS domain.
Instead, our core design principle is to formulate AR- and NAR-specific techniques tailored for speech generation, building upon the foundations of DMD and diffusionNFT.
DMD has previously demonstrated strong effectiveness in few-step image~\citep{cai2025zimage} and video~\citep{yuan2026helios, zhao2026causal} generation.
DMOSpeech~\citep{li2024dmospeech, li2026dmospeech2} first proposed applying DMD to NAR diffusion TTS, heavily relying on an auxiliary metric loss.
Although they found that model performance degrades significantly without this metric loss, our work demonstrates that the distilled student model can inherit the majority of the teacher's capabilities relying solely on the distribution matching loss.
Furthermore, we observe that directly applying DMD to AR diffusion exacerbates the exposure bias problem.
To resolve this issue, we propose integrating a Self-Forcing mechanism~\citep{huang2026selfforcing} during training.
For the RL component, diffusionNFT~\citep{zheng2025diffusionnft} serves as an algorithm specifically designed for diffusion models, sidestepping complex likelihood computations while aligning with the pretraining objectives.
The original authors demonstrated that this algorithm exhibits superior efficiency, performance, and stability compared to prior approaches such as Flow-GRPO~\citep{liu2026flowgrpo}.
In our context, we find that a set of simple reward functions can effectively boost the performance of TTS models across various dimensions, including robustness, speaker similarity, and overall speech quality.
However, when applied to AR TTS, we discovered that this same set of rewards induces reward hacking, which abnormally stretches the duration of the synthesized speech.
Consequently, we further propose the addition of a duration-based reward penalty to mitigate this phenomenon.
Finally, we explore the feasibility of conducting few-step distillation and RL concurrently~\citep{jiang2025dmdr}.
Experimental results demonstrate that \ttsname{} not only achieves performance comparable to the teacher model, \ttsold{}, but also yields a 7$\times$ to 20$\times$ acceleration in inference speed.
More importantly, all experiments are conducted entirely on pure text data without requiring any paired speech supervision.
To ensure the entire post-training framework remains highly practical and resource-efficient, we also leverage Low-Rank Adaptation (LoRA)~\citep{hu2022lora} to minimize computational overhead.
Comprehensive ablation experiments are conducted to validate the effectiveness of our proposed methods.
Our comparative analysis between NAR and AR TTS diffusion models reveals the unique advantages inherent to each architectural paradigm regarding robustness and naturalness.
Furthermore, we deduce that the dominant factor influencing final distillation quality is the intrinsic capability of the teacher model, rather than the specific strategy of jointly operating distillation and RL.
Our main contributions are summarized as follows:

\begin{itemize}
    \item We propose a unified post-training framework that seamlessly integrates few-step distillation and reinforcement learning to boost both the performance and efficiency of AR and NAR diffusion TTS.
    We adopt DMD and diffusionNFT as our foundational algorithms and resolve AR-specific challenges, such as exposure bias and duration-related reward hacking, by introducing Self-Forcing and a duration-based reward, respectively.
    \item Based on the proposed framework, we present \ttsname{}, a series of diffusion-based TTS models.
    We empirically demonstrate that \ttsname{} achieves performance comparable to its teacher model, \ttsold{}, while delivering a 7$\times$ to 20$\times$ acceleration in inference speed.
    \item We conduct comprehensive ablation experiments to validate the effectiveness of the proposed methodology.
    Our detailed analysis of AR and NAR diffusion TTS models highlights the distinct advantages of each model type regarding robustness and naturalness.
    We further establish that the performance of the teacher model serves as the dominant factor dictating distillation quality, superseding the impact of joint RL-distillation optimization.
    \item The entire post-training framework is designed to be highly practical, computationally efficient, and requires only text data.
    Moreover, we utilize LoRA to enable parameter-efficient fine-tuning.
    We show that LoRA achieves generation performance on par with full-parameter fine-tuning, while providing over a 10$\times$ reduction in memory consumption.
    \item We will release the training code and inference scripts for \ttsname{}.
\end{itemize}
\section{Related Work}

\subsection{Autoregressive Diffusion Models}
Autoregressive (AR) diffusion models~\citep{ho2022video, han2023ssd, lee2023sequential, arriola2025blockdiff} represent a family of diffusion frameworks designed to generate data in a sequential manner.
While they share the same probabilistic formulation as discrete AR language models, AR diffusion models directly partition continuous sequential data into smaller blocks instead of converting features into discrete tokens for modeling.
Consequently, they are exceptionally well-suited for processing sequential yet continuous data, such as video and audio.
In the domain of audio generation, AR diffusion models have been successfully employed for waveform generation~\citep{benita2024diffar}, music generation~\citep{wang2024whole, li2024jen, jiang2025diffrhythm2}, TTS~\citep{liu2024ardit}.
ARDiT~\citep{liu2024ardit} is the pioneering work that introduced AR diffusion to TTS.
It decomposes the latent representations of mel-spectrograms into several blocks of equal size, generating each block sequentially conditioned on the preceding blocks.
However, similar to non-autoregressive (NAR) models, ARDiT still relies on explicitly predicting the speech duration prior to generation.
Our AR TTS model inherits the architectural paradigm of ARDiT and is built upon the NAR \ttsold{} backbone with minimal modifications.
Furthermore, we introduce an end-of-prediction (\eop{}) frame, which enables the model to autonomously terminate the generation process and obviates the need for predefined generation lengths.

\subsection{Reinforcement Learning for TTS}
Most previous works attempting to integrate reinforcement learning (RL) into TTS are built upon AR architectures utilizing discrete representations~\citep{anastassiou2024seed, du2025cosyvoice3, hu2026qwen3tts}.
This architectural choice makes it entirely natural to migrate mature RL algorithms, such as Direct Preference Optimization (DPO)~\citep{rafailov2023dpo} and Group Relative Policy Optimization (GRPO)~\citep{shao2024deepseekmath}, directly into the TTS domain.
For diffusion models, however, computing the exact log-likelihood is a non-trivial challenge, thereby making the direct application of standard RL algorithms difficult.
To address this, F5R-TTS~\citep{sun2025f5r} bypasses the issue by probabilistically modeling the network output.
Alternatively, FlowTTS-GRPO~\citep{wang2026flowttsgrpo} and GLASS~\citep{kang2026glass} utilize Flow-GRPO~\citep{liu2026flowgrpo} to compute log-likelihoods during the reverse process of the diffusion model.
This approach requires the original flow-matching model, which is based on an ordinary differential equation (ODE), to first be transformed into its stochastic differential equation (SDE) equivalent.
Unfortunately, the objective function of Flow-GRPO has been proven to be inherently noisy~\citep{wang2026grpoguard, zheng2025diffusionnft}, leading to training instability.
Moreover, the requisite ODE-to-SDE conversion significantly complicates the overall training procedure.
Recent algorithmic advances, such as Advantage Weighted Matching (AWM)~\citep{xue2025awm} and diffusionNFT~\citep{zheng2025diffusionnft}, elegantly address these challenges by circumventing log-likelihood estimation altogether and operating directly on the forward ODE process.
Our \ttsname{} adopts diffusionNFT as the core RL algorithm to enhance the generation capabilities of diffusion TTS, thereby directly benefiting from its superior stability and efficiency.

\subsection{Few-step Distillation for Diffusion TTS}
Existing few-step distillation methods for diffusion models can be broadly categorized into two paradigms: trajectory matching and distribution matching.
Trajectory matching techniques, such as progressive distillation~\citep{salimans2022progressive} and consistency distillation~\citep{song2023consistencymodel}, explicitly align the sampling trajectories of the student model with those of the teacher model across a significantly reduced number of steps.
In contrast, distribution matching methods, best represented by Distribution Matching Distillation (DMD)~\citep{yin2024dmd, yin2024dmd2}, aim to directly minimize the distribution divergence between the teacher and the student.
Previous research focused on distilling diffusion TTS into few-step models has predominantly adopted trajectory matching approaches.
For instance, ProDiff~\citep{huang2022prodiff} was an early attempt to apply progressive distillation to diffusion TTS.
Drawing inspiration from MeanFlow~\citep{geng2026meanflow}, IntMeanFlow~\citep{wang2026intmeanflow} matches the predicted velocity of the student model to the average velocity of the teacher within specific integration intervals.
Similarly, DSFlow~\citep{lin2026dsflow} proposed a dual-supervision framework that functions as a hybrid of consistency distillation and MeanFlow.
It not only enforces endpoint matching between the teacher and the student, akin to consistency distillation, but also incorporates average velocity matching to bolster training stability.
In contrast to trajectory matching, the application of distribution matching for few-step TTS distillation remains extremely underexplored, despite DMD being a leading choice in both image~\citep{cai2025zimage} and video generation~\citep{huang2026selfforcing, zhao2026causal}.
DMOSpeech~\citep{li2024dmospeech} represents the first successful attempt to apply DMD to diffusion TTS.
It directly adapted DMD2~\citep{yin2024dmd2} to a diffusion TTS model and further integrated metric optimization to guarantee the robustness and voice cloning fidelity of the resulting student model.
Our \ttsname{} also employs DMD as its foundational distillation strategy, but expands upon it by integrating recent advancements such as decoupled DMD~\citep{liu2025ddmd} and Self-Forcing~\citep{huang2026selfforcing} to further elevate synthesis performance.
Different from DMOSpeech, our empirical findings demonstrate that DMD performs exceptionally well for diffusion TTS even without the reliance on auxiliary metric optimization.
Furthermore, we explore the relatively uncharted territory of conducting few-step distillation and RL concurrently within the same training phase~\citep{jiang2025dmdr}.
\begin{figure}[t]
\centering
\setlength{\belowcaptionskip}{-.5cm}
\includegraphics[width=\columnwidth]{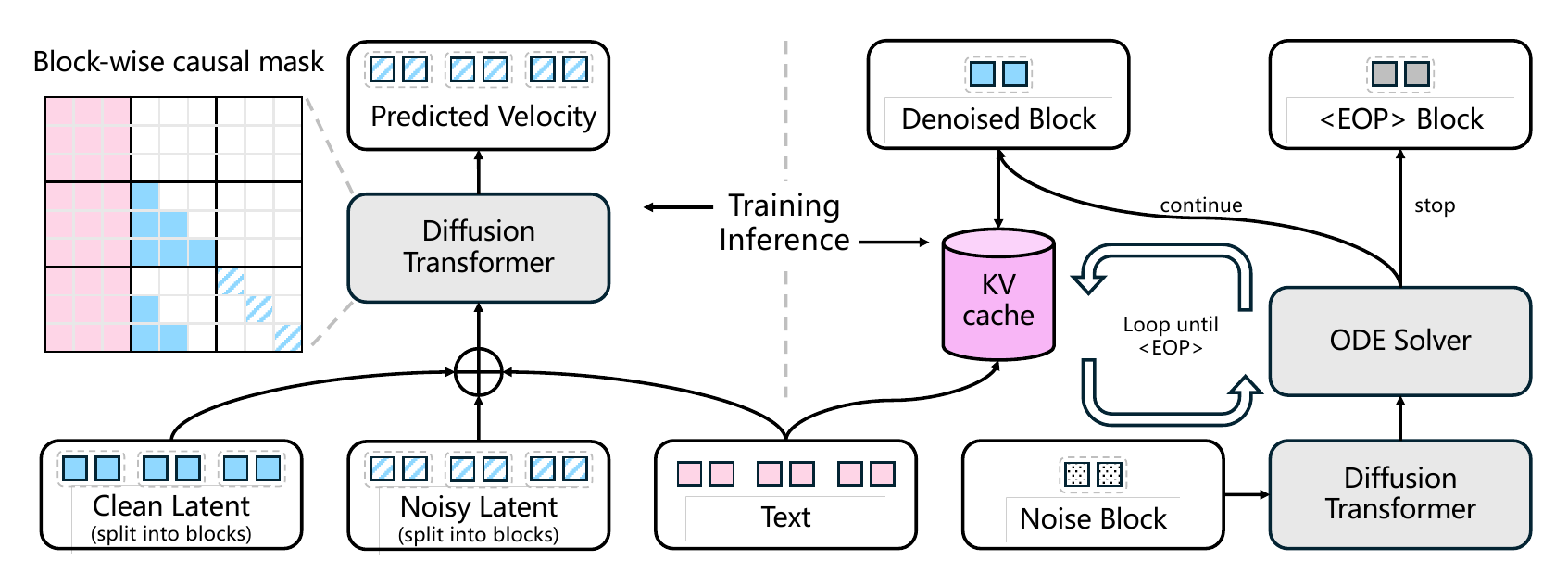}
\caption{Overview of the AR diffusion TTS model based on block conditional flow matching (BCFM) described in Section~\ref{subsection:bcfm}.
\emph{Left}: The training paradigm of BCFM.
The three inputs are concatenated along the time axis and fed into the Diffusion Transformer to predict the velocity of the noisy latent.
The model is efficiently trained by splitting the latent sequence into blocks and applying a block-wise causal mask.
\emph{Right}: The inference process of BCFM.
The model denoises blocks autoregressively until it encounters a block containing \eop{} frames.
The latest denoised block is subsequently fed into the KV-cache to reduce memory consumption.}
\label{figure:bcfm}
\end{figure}

\section{From Non-autoregressive to Autoregressive Diffusion TTS}
\label{section:bcfm}
\subsection{\ttsold{} as the NAR TTS model}
We adopt \ttsold{}~\citep{xin2026audiodit}, a state-of-the-art diffusion TTS model, as our foundational NAR TTS architecture.
Here, we briefly introduce the core mechanics of \ttsold{} for clarity, omitting exhaustive technical details.
We refer readers to the original paper for a comprehensive description.
\ttsold{} employs conditional flow matching (CFM)~\citep{lipman2024fm} to train a continuous normalizing flow~\citep{torchdiffeq} for TTS.
The generation process is modeled as an ordinary differential equation (ODE), $dz_{t}=v_{t}dt$, which transports standard Gaussian noise $z_{0}$ to the target speech latents $z_{1}$ along a velocity field $v_{t}$.
Given a specific time step $t$, a noisy speech latent is constructed by linearly interpolating $z_{0}$ and $z_{1}$~\citep{liu2022recflow}, formulated as $z_{t} = (1-t) z_{0} + tz_{1}$.
The model is then optimized to predict the ground-truth (GT) target velocity $(z_{1} - z_{0})$:
\begin{equation}
\label{eq:cfm_loss}
    \mathcal{L}_{\text{CFM}} = \mathbb{E}_{t, z_{0}, z_{1}} \big\|(z_{1} - z_{0}) - v(z_{t}, t, z_{ctx}, q; \theta) \big\|^{2},
\end{equation}
where $z_{ctx}$ represents the clean latent of the prompt audio, $q$ denotes the text condition, and $\theta$ represents the trainable parameters of the model.
The architecture of \ttsold{} comprises a stack of Diffusion Transformer (DiT)~\citep{peebles2023dit} blocks.
Each block incorporates a cross-attention module specifically designed to learn the text-to-speech alignment.

\subsection{Autoregressive Diffusion TTS with Block Conditional Flow Matching}
\label{subsection:bcfm}
We build the AR diffusion TTS model based on \ttsold{} with minimal architectural modifications.
Following the paradigm introduced by ARDiT~\citep{liu2024ardit}, we transition the NAR \ttsold{} to its AR variant through the following three steps:
(1) removing the cross-attention modules in each DiT block and prepending the text sequence before the speech sequence as input;
(2) splitting the input speech sequence into small, equally-sized blocks along the time axis;
(3) constructing a block-wise causal mask to ensure that each block only attends to the text and preceding blocks.
We denote this AR variant as block CFM (BCFM), and illustrate the overall training and inference paradigm in Fig.~\ref{figure:bcfm}.

Let $L$ and $B$ denote the length of $z_{1}$ and the predefined block size, respectively.
Splitting $z_{1}$ results in a sequence of $M$ blocks $\left[ z_{1}^{1}, z_{1}^{2}, ..., z_{1}^{M}\right]$, where $M= \lceil L/B\rceil$ denotes the total number of blocks.
As described in ARDiT~\citep{liu2024ardit}, BCFM can be efficiently trained by concatenating the text sequence, the clean latent, and the noisy sequence together as input, followed by the application of a block-wise causal mask as depicted in Fig.~\ref{figure:bcfm}.
Crucially, the noisy latent is also obtained via linear interpolation, but with an independent time step randomly sampled for each block.
Applying the block-wise causal mask ensures that each noisy block is strictly conditioned on past clean blocks, the text sequence, and itself, thereby rigorously enforcing autoregressive modeling.
The training objective of BCFM takes a form similar to standard CFM:
\begin{equation}
\label{eq:bcfm_loss}
    \mathcal{L}_{\text{BCFM}} = \frac{1}{M}\sum_{i=1}^{M}\mathbb{E}_{t_{i}, z_{0}^{i}, z_{1}^{i}} \big\|(z_{1}^{i} - z_{0}^{i}) - v(z_{t}^{i}, t_{i}, z_{1}^{<i}, q; \theta) \big\|^{2}.
\end{equation}
During inference, the speech latent is generated block-by-block, with each block being denoised by an ODE solver (e.g., the Euler method).
To accelerate this sequential inference, KV-cache techniques can be applied.

One critical feature of a robust AR language model is its ability to independently determine when to stop generation.
The most prevalent method involves introducing a discrete end-of-sentence token and appending it to the end of each sequence.
For BCFM, which operates in a continuous latent space, we introduce a specialized end-of-prediction frame, denoted as \eop{}.
During training, the \eop{} frame is appended to the end of each GT latent sequence.
If necessary, multiple \eop{} frames are padded to ensure that the total sequence length $L$ is divisible by the block size $B$.
Intuitively, the numerical values of the \eop{} frame must be distinguishable from actual speech latents, yet still conform to the same statistical distribution to avoid out-of-distribution errors.
We utilize the waveform VAE proposed in \ttsold{} to encode raw waveforms into latent representations.
As detailed in the original paper~\citep{xin2026audiodit}, a KL divergence loss is applied to the VAE to regularize the latents toward a standard Gaussian distribution.
Consequently, we explicitly design the \eop{} frame to be a vector comprising half ones and half minus ones.
This design ensures that the \eop{} frame maintains zero mean and unit variance, while possessing specific values that remain highly distinct from genuine speech latents.
A conceptually similar design was proposed by \citet{jiang2025diffrhythm2}, albeit utilizing an all-ones frame.
During inference, we calculate the L1 distance between each predicted frame and the predefined \eop{} template.
The generation process is terminated if the L1 distance of any predicted frame falls below a predefined threshold, which is set to $0.2$ by default.

The most critical limitation of BCFM is its inherently poor inference efficiency, running approximately $M$ times slower than an equivalent NAR CFM model since it requires sequentially denoising each block.
This computational bottleneck makes few-step distillation exceptionally crucial for BCFM architectures.
In Section~\ref{subsection:main_results}, we demonstrate how few-step distillation effectively empowers BCFM with real-time generation capabilities.
\section{Boosting Performance with Reinforcement Learning}
\label{section:nft}

We adopt diffusionNFT~\citep{zheng2025diffusionnft} to boost the performance of our pretrained TTS models.
In this section, we first describe the preliminaries of diffusionNFT and detail how we adapt it for TTS using a specifically selected set of reward functions.
Subsequently, we introduce a novel duration reward function designed to address a reward hacking issue unique to AR diffusion TTS.

\subsection{DiffusionNFT for TTS}
DiffusionNFT~\citep{zheng2025diffusionnft} is an online, off-policy RL algorithm explicitly designed for diffusion models.
Here, NFT stands for Negative-aware Fine-Tuning, which highlights two crucial features of the algorithm: (1) it leverages not only positive data but also negative data for optimization; and (2) it optimizes the model via supervised learning rather than relying on standard Policy Gradient methods.
Specifically, let $v_{old}$ denote the sampling policy and $v_{\theta}$ denote the training policy; diffusionNFT constructs two implicit policies:
\begin{equation}
\begin{array}{ll}
    v_{\theta}^{+} &\coloneq (1-\beta) v_{old}(\hat{z}_{t}, c, t) + \beta v_{\theta}(\hat{z}_{t}, c, t) \quad \text{(implicit positive policy)},\\
    v_{\theta}^{-} &\coloneq (1+\beta) v_{old}(\hat{z}_{t}, c, t) - \beta v_{\theta}(\hat{z}_{t}, c, t) \quad \text{(implicit negative policy)},
\end{array}
\end{equation}
where $\hat{z}_{t}$ is the re-noised latent generated by the sampling policy, $c$ is the condition that depends on the specific TTS architecture, and $\beta$ is a hyperparameter.
For the predicted clean latent $\hat{z}_{1}$, we employ a set of simple yet diverse reward functions to compute a raw reward, $r^{raw}$.
This $r^{raw}$ is then normalized to $r \in [0,1]$, allowing us to interpret it as the optimality probability of $\hat{z}_{1}$~\citep{levine2018reinforcement}.
The training objective is defined as:
\begin{equation}
\label{eq:nft}
    \mathcal{L}_{\text{NFT}} = \mathbb{E}_{t, z_{0},c} \left[ r \big\| v_{\theta}^{+}(\hat{z}_{t}, c, t) - v\big\|^2 + (1-r) \big\| v_{\theta}^{-}(\hat{z}_{t}, c, t) - v\big\|^2 \right],
\end{equation}
where $v = \hat{z}_{1} - z_{0}$ represents the target velocity.
The sampling policy is continuously updated via an Exponential Moving Average (EMA):
\begin{equation}
\label{eq:nft_ema}
    \theta_{old} \leftarrow \eta_{j}\theta_{old} + (1 -\eta_{j}) \theta,
\end{equation}
where $j$ indicates the iteration step.

We adopt four rewards: Word Error Rate (WER), speaker similarity (SIM), UTMOS~\citep{saeki2022utmos}, and DNSMOS~\citep{reddy2021dnsmos}.
These metrics holistically evaluate the robustness, voice cloning capability, and audio quality of the synthesized speech.
All rewards are computed directly on the raw waveforms decoded from the predicted latent $\hat{z}_{1}$.
For each sample, we first normalize each metric to a scale of $[0,1]$ to ensure balanced contribution, and then sum them to obtain the aggregate raw reward.
Following the methodology of GRPO~\citep{shao2024deepseekmath}, we generate a group of samples for each prompt and utilize group-level statistics to calculate the final normalized reward:
\begin{equation}
\label{eq:reward}
    r_{i} = \frac{1}{2} + \frac{1}{2}\texttt{clip}\left[ \frac{r^{raw}_{i} - \texttt{mean}(r^{raw})}{\texttt{std}(r^{raw})}, -1, 1\right].
\end{equation}
For Chinese, we compute the pronunciation reward by converting the target text and the ASR hypothesis to tonal pinyin via grapheme-to-phoneme (G2P) conversion.
This makes the reward insensitive to differences between homophonic transcriptions while preserving distinctions between tones.
Prior to G2P, we apply a light normalization that lowercases the text and rewrites Arabic digit runs into their spelled-out reading, so that both sides share a common script before conversion (e.g., a numeral and its verbalized form map to the same pinyin).
The pinyin error rate (PER) is the Levenshtein distance between the tonal pinyin sequences normalized by the target sequence length.
The binary pronunciation reward is
\begin{equation}
    r_{\mathrm{wer}} = \mathbf{1}\{\mathrm{PER} = 0\},
\end{equation}
where $\mathbf{1}\{\cdot\}$ is the indicator function.

The underlying mechanism of diffusionNFT becomes readily apparent when deriving the gradient of its objective:
\begin{equation}
\begin{array}{ll}
    \nabla_{v_{\theta}}\mathcal{L}_{\text{NFT}} &= 2r \cdot \beta (v_\theta^+ - v) - 2(1-r) \cdot \beta (v_\theta^- - v)\\
    &= \underbrace{2\beta^2 (v_\theta - v^{old})}_{\text{regularization}} + \underbrace{2\beta(2r-1)(v^{old} - v)}_{\text{reinforcement}},
\end{array}
\end{equation}
where we utilize the property that $\nabla_{v_\theta} v_{old} = 0$.
Intuitively, the regularization term ensures that the training policy does not collapse catastrophically, while the latter term provides the actual reinforcement signal.
This reinforcement term incentivizes or penalizes the velocity predicted by the sampling policy based purely on the scalar reward value.
The role of $\beta$ is also evident from this gradient expansion: it directly balances training stability against optimization efficiency.
A larger $\beta$ yields a more stable but slower optimization process, and vice versa.
Interestingly, the gradient of diffusionNFT becomes mathematically identical to that of the Advantage Weighted Matching (AWM) algorithm~\citep{xue2025awm} if diffusionNFT is treated as an on-policy algorithm (i.e., setting $\eta=0$ and $v_{\theta} = v^{old}$).

Unlike previous Policy Gradient methods~\citep{liu2026flowgrpo, wang2026grpoguard} that are formulated upon the reverse diffusion process, diffusionNFT is inherently forward-consistent.
It operates directly on the forward ODE process, ensuring strict mathematical alignment with the pretraining phase.
Furthermore, because it is likelihood-free, it accommodates arbitrary ODE solvers rather than being restricted to specialized SDE solvers.
Consequently, we directly solve the original ODE using the Euler method combined with adaptive projection guidance, a strategy proven highly effective in \ttsold{}~\citep{xin2026audiodit}.

\subsection{Alleviating Reward Hacking in AR TTS with a Duration Reward}
\label{subsection:duration_reward}
During the sampling phase of NAR TTS, we approximate the target duration based on the input text length prior to generation; hence, all generated samples within a group share the same duration.
However, for AR TTS, the model itself dynamically determines the duration via the prediction of the \eop{} frame for each sample.
In our preliminary experiments, we discovered that this autoregressive flexibility induces a severe reward hacking problem.
Specifically, as RL training proceeds, the inferred duration of AR samples becomes abnormally long, rendering the synthesized speech severely unnatural.
We trace this phenomenon to the fact that samples with an artificially slow speaking rate tend to score higher rewards, which is intuitive since slower, over-articulated speech is significantly easier for an ASR model to transcribe perfectly.

To counteract this degenerate behavior, we propose an auxiliary duration reward tailored for AR TTS.
The core assumption is that the synthesized speech should naturally exhibit a speaking rate similar to that of the prompt audio.
Let $q$ and $q_{\mathrm{ctx}}$ denote the target and prompt texts, and let $\hat{\ell}$ and $\ell_{\mathrm{ctx}}$ denote the sampled and prompt audio durations, respectively.
We estimate the target duration at the prompt's speaking rate as $\ell_{\mathrm{ref}} = \ell_{\mathrm{ctx}} |q| / |q_{\mathrm{ctx}}|$.
The binary duration reward is
\begin{equation}
    r_{\mathrm{dur}}
    = \mathbf{1}\!\left\{
        \left|\hat{\ell} - \ell_{\mathrm{ref}}\right|
        \le \gamma\,\ell_{\mathrm{ref}}
    \right\},
\end{equation}
where $\gamma$ is the relative duration tolerance, set to $0.2$ by default.
This targeted duration reward decisively penalizes the model if the speaking rate of the synthesized speech diverges excessively from the prompt, successfully eliminating the reward hacking problem in AR architectures.

\section{Accelerating Inference with Few-step Distillation}
\label{section:dmd}

We employ distribution matching distillation (DMD)~\citep{yin2024dmd, yin2024dmd2} to distill a pretrained diffusion TTS model into a few-step generator.
Similar to the previous section, we first formulate the application of DMD to the TTS domain.
Subsequently, we propose the integration of Self-Forcing~\citep{huang2026selfforcing} to mitigate the exposure bias inherent in AR diffusion TTS.

\subsection{DMD for TTS}
DMD~\citep{yin2024dmd, yin2024dmd2} is a few-step distillation algorithm tailored for diffusion models, which explicitly matches the output distribution of a few-step student model to that of a pretrained teacher model.
Denoting the data distributions of the teacher and student models as $p_{\text{real}}$ and $p_{\text{fake}}$, respectively, DMD minimizes the reverse KL-divergence between these two distributions:
\begin{equation}
    \mathcal{L}_{\text{DMD}} = \mathbb{E}_{z_{1} \sim p_{\text{fake}}} \left( \log\left(\frac{p_{\text{fake}}}{p_{\text{real}}}\right) \right).
\end{equation}
While directly computing this objective is intractable, its gradient with respect to the model parameters can be estimated as:
\begin{equation}
\label{eq:dmd_score}
    \nabla_{\theta} \mathcal{L}_{\text{DMD}} = \mathbb{E}_{z_{0}, \hat{z}_{1}=G_{\theta}(z_{0},\tau)} \left[ -\left(s_{\text{real}}(\hat{z}_{1}) - s_{\text{fake}}(\hat{z}_{1})\right) \frac{dG}{d\theta}\right],
\end{equation}
where $G_{\theta}$ represents the few-step student model and $\tau$ is the time step fed into the student.
Here, $s_{\text{real}}(\hat{z}_{1}) = \nabla_{\hat{z}_{1}}\log{p_{\text{real}}}(\hat{z}_{1})$ and $s_{\text{fake}}(\hat{z}_{1}) = \nabla_{\hat{z}_{1}}\log{p_{\text{fake}}}(\hat{z}_{1})$ denote the score functions~\citep{vincent2011connection} of the real and fake distributions, respectively.
As proven in previous works~\citep{song2020score, liu2024ardit}, the scores of the noisy latent $\hat{z}_{t}$ can be analytically derived from the outputs of diffusion or flow-matching models.
Therefore, DMD re-noises the sampled latent $\hat{z}_{1}$ to compute the distillation objective.
According to \citet{liu2024ardit}, for continuous flow-matching models, the score function is given by:
\begin{equation}
\label{eq:v2s}
    s(\hat{z}_{t}, t) = -\frac{\hat{z}_{t}}{1-t} + \frac{t}{1-t}v_{t},
\end{equation}
where $t$, distinct from the student generation step $\tau$, represents the time step used for re-noising $\hat{z}_{1}$.
Plugging Eq.~\ref{eq:v2s} into Eq.~\ref{eq:dmd_score} and substituting $\hat{z}_{1}$ with $\hat{z}_{t}$ yields the practical gradient form of DMD used in our implementation:
\begin{equation}
\label{eq:dmd_v}
\nabla_{\theta}  \mathcal{L}_{\text{DMD}} = \mathbb{E}_{z_{0}, \hat{z}_{1}=G_{\theta}(z_{0}, \tau)} \left [ - w_{t} \frac{t}{1-t} \left(v_{\text{real}}(\hat{z}_{t}, c, t) - v_{\text{fake}}(\hat{z}_{t}, c, t) \right) \frac{dG}{d\theta} \right],
\end{equation}
where $w_{t}$ is a weight function.
By default, we set $w_{t} = (1-t)/t$.
Intuitively, this gradient forces the student velocity to align with the real velocity approximated by the teacher model.
Similar to the original algorithm, we train an auxiliary flow-matching model on the samples generated by the student (i.e., $\hat{z}_{1}$) to approximate $v_{\text{fake}}$.
This fake model is trained in alternation with the student model.

In practice, classifier-free guidance (CFG), which combines both conditional and unconditional real velocities, is employed to enhance the conditioning signal: $v_{\text{real}}^{\text{CFG}} = v_{\text{real}}(\hat{z}_{t}, c, t) + \alpha \left(v_{\text{real}}(\hat{z}_{t}, c, t) - v_{\text{real}}(\hat{z}_{t}, \varnothing, t)\right)$.
Here, $\alpha$ represents the guidance scale and is set to $4.0$ by default.
As demonstrated in decoupled DMD (D-DMD)~\citep{liu2025ddmd}, replacing $v_{\text{real}}$ with $v_{\text{real}}^{\text{CFG}}$ in Eq.~\ref{eq:dmd_v} decomposes the gradient into two terms:
\begin{equation}
\label{eq:ddmd}
    \nabla_{\theta}  \mathcal{L}_{\text{D-DMD}} = \mathbb{E}_{z_{0}, \hat{z}_{1}=G_{\theta}(z_{0}, \tau), t_{1}, t_{2}} \left [ - \left\{ \underbrace{\left(v_{\text{real}}(\hat{z}_{t_{1}}, c, t_{1}) - v_{\text{fake}}(\hat{z}_{t_{1}}, c, t_{1})\right)}_{\text{distribution matching (DM)}} + \alpha\underbrace{\left(v_{\text{real}}(\hat{z}_{t_{2}}, c, t_{2}) - v_{\text{real}}(\hat{z}_{t_{2}}, \varnothing, t_{2})\right)}_{\text{CFG}} \right\} \frac{dG}{d\theta} \right].
\end{equation}
D-DMD empirically demonstrated that the DM term acts as a regularizer for training stability, whereas the CFG term serves as the primary engine driving few-step distillation.
Consequently, the time step for the DM term, $t_{1}$, should be globally sampled across the entire schedule.
Conversely, the time step for the CFG term, $t_{2}$, should be concentrated strictly within the unresolved noise-level range of the student model, specifically $\left[ \tau, 1\right]$.
Therefore, we independently sample $t_{1}$ from $\left[ 0, 1\right]$ and $t_{2}$ from $\left[ \tau, 1\right]$.
In preliminary experiments, we found that D-DMD (Eq.~\ref{eq:ddmd}) exhibited superior performance compared to the original DMD formulation (Eq.~\ref{eq:dmd_v}); hence, we utilize D-DMD throughout all subsequent experiments.

\subsection{Solving Exposure Bias using Self-Forcing in AR TTS}
\label{subsection:self_forcing}
Standard DMD requires sampling from the student model to compute the distillation objective.
While this is straightforward for NAR CFM architectures, it becomes exceedingly complex for BCFM.
First, sampling is hindered by the inherently poor inference efficiency of AR models.
Second, the gradient must be back-propagated from the final block all the way back to the first block, rendering the training process highly susceptible to error accumulation.
Incorporating supervised GT data and utilizing the teacher-forcing mechanism described in Section~\ref{section:bcfm} can bypass this sampling bottleneck.
However, doing so inevitably introduces exposure bias~\citep{bengio2015scheduled}, a long-standing training-inference mismatch problem prevalent in AR sequence modeling.

To resolve this dilemma, we adapt Self Forcing (SF)~\citep{huang2026selfforcing}, an algorithmic technique originally proposed for video generation that jointly circumvents the sampling bottleneck and eliminates exposure bias.
Specifically, SF introduces two key modifications during the sampling phase: (1) for each block, it selects a single random time step and enables gradient computation only at this step; and (2) it detaches the inferred block from the computation graph before loading it into the KV-cache.
Both techniques significantly reduce memory consumption during training.
More importantly, the detachment operation ensures that gradients are not back-propagated along the temporal axis.
This truncation not only prevents error accumulation but also forces the student model to explicitly learn how to generate accurate predictions conditioned on its own imperfectly inferred historical blocks.
Empirically, we find that SF effectively improves both the training efficiency and the overall stability of BCFM distillation.
\begin{algorithm}[t]
\caption{Joint Distillation and Reinforcement (DMD\,+\,diffusionNFT) for AR and NAR diffusion TTS}
\label{alg:dmdr}
\begin{algorithmic}[1]
\Require frozen teacher $v_{\text{real}}$; student $v_\theta$, fake model $v_{\text{fake}}$,
         sampling policy $v_{\text{old}}$ (LoRA copies of one full model);
         group size $G$; cold-start step $T_c$; weights $\lambda_{\text{DMD}},\lambda_{\text{NFT}}$
\State initialize $v_\theta, v_{\text{fake}}, v_{\text{old}} \leftarrow v_{\text{real}}$
\For{each step $g$ with a prompt batch $c=(z_{ctx},q)$}
  \State sample a group $\{\hat{z}^{(i)}_1\}_{i=1}^{G}$ from $v_\theta$
         \Comment{for BCFM, utilize Self-Forcing (Section~\ref{subsection:self_forcing})}
  \For{$i=1,\dots,G$}
    \State update $v_{\text{fake}}$ on $\text{sg}[\hat{z}^{(i)}_1]$ \Comment{Eq.~\ref{eq:cfm_loss} or Eq.~\ref{eq:bcfm_loss}}
    \If{$g \ge T_c$} decode $\hat{z}^{(i)}_1$, evaluate rewards $\rightarrow r_i$ (Eq.~\ref{eq:reward})
    \EndIf
  \EndFor
  \State $\mathcal{L}_{\text{DMD}} \leftarrow$ D-DMD over all $G$ samples \Comment{Eq.~\ref{eq:ddmd}}
  \State $\mathcal{L}_{\text{NFT}} \leftarrow 0$;\quad
   \textbf{if} $g \ge T_c$ \textbf{then} $\mathcal{L}_{\text{NFT}} \leftarrow$ diffusionNFT with $v_{\text{old}}$ and $\{r_i\}$ (Eq.~\ref{eq:nft})
  \State update $v_\theta$ with $\mathcal{L}_{\text{DMDR}}=\lambda_{\text{DMD}}\mathcal{L}_{\text{DMD}}+\lambda_{\text{NFT}}\mathcal{L}_{\text{NFT}}$ \Comment{Eq.~\ref{eq:dmdr}}
  \State \textbf{if} $g \ge T_c$ \textbf{then} EMA-update $v_{\text{old}}\leftarrow v_\theta$ \Comment{Eq.~\ref{eq:nft_ema}}
\EndFor
\end{algorithmic}
\end{algorithm}

\section{Combining Reinforcement and Distillation Together}
\label{section:dmdr}

To further elevate the performance of distilled models, we investigate the simultaneous optimization of RL and distillation within a unified stage.
While DMD-R~\citep{jiang2025dmdr} posits that joint training is intuitively superior to sequential optimization, we argue for two more compelling theoretical and practical motivations:
\begin{enumerate}
    \item \textbf{Distillation acts as an inherent regularizer for RL.}
    Most RL algorithms, including diffusionNFT, require a regularization term in their objectives to prevent policy collapse.
    Since distillation algorithms explicitly match the trajectories or distributions between the teacher and student models, they can naturally substitute the KL-regularization term typically mandated in RL objectives.
    \item \textbf{RL enables the student to surpass the teacher's upper bound.}
    Inherently, the generation quality of a distilled model is bottlenecked by the capabilities of its teacher.
    To break this performance ceiling, methods like DMD2~\citep{yin2024dmd2} incorporate adversarial training, which inevitably relies on paired supervised data.
    In contrast, RL operates entirely free of supervised speech data, making it a more elegant and suitable approach for pushing the student beyond the teacher's limits.
\end{enumerate}

To unify the two algorithms, we formulate the joint objective as a weighted sum of the DMD and diffusionNFT losses:
\begin{equation}
\label{eq:dmdr}
    \mathcal{L}_{\text{DMDR}} = \lambda_{\text{NFT}} \mathcal{L}_{\text{NFT}} + \lambda_{\text{DMD}} \mathcal{L}_{\text{DMD}},
\end{equation}
where $\lambda_{\text{NFT}}$ and $\lambda_{\text{DMD}}$ control the relative weights of the two terms, respectively.
By default, we set $\lambda_{\text{NFT}} = 1.0$ and $\lambda_{\text{DMD}} = 0.1$.
To stabilize the initial training phase, we introduce a cold-start threshold $T_{c}$, optimizing the model solely with the DMD objective prior to reaching this step.
Additionally, inspired by GDMD~\citep{dong2026gdmd}, we compute the DMD loss across all samples within a group rather than resampling a single independent instance.
Note that, during joint training, the identical group of samples generated by the current training policy $v_\theta$ is shared across both the DMD and diffusionNFT objectives.
As detailed in Section~\ref{section:nft}, diffusionNFT is an off-policy algorithm that expects samples drawn from the sampling policy $v_{\text{old}}$.
Strictly adhering to this would introduce a computationally prohibitive double-sampling overhead, since DMD natively draws samples from $v_{\theta}$.
Therefore, we directly reuse the $v_\theta$-sampled group as a surrogate.
This approximation is theoretically justified because $v_{\text{old}}$ is maintained as an Exponential Moving Average (EMA) of $v_\theta$ and closely tracks its distribution, especially after the cold-start stage.

The joint training framework necessitates maintaining four models in memory: a student model (the training policy), a teacher model, a fake model, and a sampling policy, leading to intensive GPU memory consumption.
To mitigate this memory bottleneck, we leverage LoRA~\citep{hu2022lora}, retaining only a single copy of the full-parameter base model.
Consequently, the student model, the fake model, and the sampling policy are efficiently instantiated as independent LoRA modules attached to this shared, frozen base model.
Specifically, we apply LoRA adapters to all linear projections within the attention modules and the feed-forward networks of the DiT blocks.
In our preliminary experiments, we discovered that LoRA not only substantially reduces memory requirements but achieves better or comparable performance to full-parameter fine-tuning.
Therefore, we uniformly adopt this LoRA-based configuration across all subsequent experiments.

The complete, unified post-training framework is summarized in Algorithm~\ref{alg:dmdr}.
\section{Experiments}

\subsection{Setup}
\paragraph{Data}
For the pretraining of the BCFM architecture, we utilize a curated internal dataset containing $100$K hours of Chinese and English speech, which is identical to the dataset used for the NAR model~\citep{xin2026audiodit}.
Following the scaling setting demonstrated in \ttsold{}, we scale up the parameter size of BCFM and correspondingly expand the pretraining dataset to $1$M hours.

Our proposed post-training framework requires only text data and optional prompt audio, without any paired speech supervision.
To construct the fine-tuning dataset, we internally collected 900 sentences designed to encompass challenging linguistic phenomena, such as complex pronunciations, word repetitions, and code-switching.
The prompt audio clips are randomly sampled from the pretraining dataset.

All audio data are sampled at 24~kHz.
The maximum audio duration allowed during training is cropped to 60 seconds.

\paragraph{Training Details}
We adopt two versions of the \ttsold{} model, comprising $1$B and $3.5$B parameters respectively, to serve as our NAR baselines for post-training.
Correspondingly, we train two AR variants based on the BCFM architecture, featuring $0.75$B and $2.5$B parameters respectively.
The parameter count of the AR models is smaller than that of their NAR counterparts because the cross-attention modules are removed in the AR architecture.

By default, we execute the following sequential procedure for our unified post-training framework.
Initially, we apply RL (diffusionNFT) to boost the fundamental performance of the pretrained model.
Subsequently, utilizing this RL-reinforced model as the teacher, we jointly train a few-step student model utilizing both DMD and diffusionNFT.
The standard distillation step is set to $2$, and the RL group size is configured to $16$.
Regarding the parameter-efficient fine-tuning, we set the LoRA rank to $128$ for the smaller models and $256$ for the larger models.

All models are optimized using the AdamW optimizer~\citep{loshchilov2018adamw}, with moving average coefficients configured as $\beta_{1}=0.9$ and $\beta_{2}=0.95$.

\paragraph{Evaluation Metrics}
Following the established methodology of \ttsold{}~\citep{xin2026audiodit}, we comprehensively evaluate the TTS models across four primary dimensions: intelligibility, zero-shot voice cloning capability, naturalness, and overall acoustic quality.
These dimensions are quantified by four objective metrics: Character/Word Error Rate (CER/WER), Speaker Similarity (SIM), UTMOSv2~\citep{baba2024utmosv2}, and DNSMOS~\citep{reddy2021dnsmos}.
It is important to note that these metrics (excluding UTMOSv2) simultaneously serve as the reward functions during diffusionNFT optimization.
This dual-use could induce a reward hacking phenomenon, where the model learns to inflate the metric scores without achieving any genuine perceptual improvement in the synthesized speech.
To ensure that our reinforced models do not suffer from this illusion, we adopt UTMOSv2~\citep{baba2024utmosv2}—an updated and more robust iteration of the original UTMOS—for our final evaluation.
We do not substitute the other metrics because CER/WER is difficult to hack via simple acoustic manipulation, and SIM empirically exhibits limited susceptibility to extreme inflation via RL in our setup.
We adhere to the exact evaluation protocol outlined in \ttsold{}~\citep{xin2026audiodit} to compute CER/WER, SIM, and DNSMOS, and utilize the official HuggingFace checkpoint\footnote{\url{https://huggingface.co/sarulab-speech/UTMOSv2}} to measure UTMOSv2.

Additionally, the real-time speed (RTFx) is recorded to evaluate the absolute inference efficiency of all proposed and baseline models.
All RTFx measurements are conducted on the seed-ZH benchmark utilizing a single NVIDIA H800 GPU.

\subsection{Main Results}
\label{subsection:main_results}
\begin{table}[t]
\centering
\captionsetup{type=table} 
\caption{Objective evaluation results on robustness and cloning similarity of \ttsname{} on the Seed benchmark~\citep{anastassiou2024seed}. Baseline results are taken from prior work or evaluated by us. \textbf{Bold} and \underline{underline} indicate the best and second-best ranked scores, respectively.}
\label{tab:seed_benchmark_wer}
\footnotesize
\begin{tabular}{@{}lcccccc@{}}
\toprule
\multirow{2}{*}{\textbf{Model}} & \multicolumn{2}{@{}c}{\textbf{ZH}} & \multicolumn{2}{@{}c}{\textbf{EN}} & \multicolumn{2}{@{}c}{\textbf{ZH-Hard}} \\
 & \textbf{CER (\%)} $\downarrow$ & \textbf{SIM} $\uparrow$ & \textbf{WER (\%)} $\downarrow$ & \textbf{SIM} $\uparrow$ & \textbf{CER (\%)} $\downarrow$ & \textbf{SIM} $\uparrow$ \\
\midrule
GT & 1.26 & 0.755 & 2.14 & 0.734 & - & - \\
\midrule
\multicolumn{5}{@{}l}{\textbf{NAR Models}} \\
Seed-DiT~\citep{anastassiou2024seed} & 1.18 & 0.809  & 1.73 & 0.790  & -  & - \\
F5-TTS~\citep{chen2024f5tts} & 1.56 & 0.741 & 1.83 & 0.647 & 8.67 & 0.713 \\
F5R-TTS~\citep{sun2025f5r} & 1.37 & 0.754 & - & -  & 8.79 & 0.718 \\
ZipVoice~\citep{zhu2025zipvoice} & 1.40 & 0.751 & 1.64 & 0.668 & - & - \\
Qwen-Audio-3.0-Gen-Preview~\citep{dai2026qwenaudio3genpreview} & 1.06 & \underline{0.819} & 1.61 & 0.805 & 8.25 & \textbf{0.808} \\
AuK~\citep{ma2026auk} & 1.02 & 0.814 & \textbf{1.02} & 0.788 & 5.91 & 0.782 \\
\midrule
\multicolumn{5}{@{}l}{\textbf{AR Models}} \\
Seed-ICL~\citep{anastassiou2024seed} & 1.12 & 0.796 & 2.25 & 0.762 & 7.59 & 0.776\\
Qwen3-TTS~\citep{hu2026qwen3tts} & 1.22 & 0.770  & \underline{1.23} & 0.717  & 6.76  & 0.748 \\
VoxCPM2~\citep{zhou2026voxcpm2} & 0.97 & 0.795 & 1.84 & 0.753 & 8.13 & 0.753 \\
CosyVoice3.5 & \underline{0.87} & 0.797  & 1.57 & 0.738  & 5.71 & 0.786 \\
Qwen-Audio-3.0-TTS~\citep{xiang2026qwenaudio3tts} & \textbf{0.84} & 0.792 & 1.54 & 0.762 & 7.00 & 0.768 \\
\midrule
\multicolumn{5}{@{}l}{\textbf{Ours Pretrained Models}} \\
NAR-1B-16step~\citep{xin2026audiodit} & 1.12  & 0.814  & 1.75 & 0.784  & 6.30  & 0.789 \\
NAR-3.5B-16step~\citep{xin2026audiodit}  & 1.11 & \textbf{0.822}  & 1.52 & \underline{0.807} & 6.18  & \underline{0.801} \\
AR-0.75B-16step & 1.34  & 0.812  & 1.64 & 0.792  & 7.34  & 0.791 \\
AR-2.5B-16step & 1.36  & 0.809  & 2.34 & 0.779  & 7.04  & 0.788 \\
\midrule
\multicolumn{5}{@{}l}{\textbf{Ours Reinforced Models (Teacher)}} \\
NAR-1B-NFT & 1.11  & 0.815  & 1.71 & 0.782  & 5.23  & 0.787 \\
NAR-3.5B-NFT  & 1.08 & \textbf{0.822}  & 1.31 & \textbf{0.808} & \underline{5.01} & 0.798 \\
AR-0.75B-NFT & 1.29  & 0.811  & 1.64 & 0.788  & 6.43 & 0.789 \\
AR-2.5B-NFT & 1.23  & 0.811  & 1.76 & 0.786  & 6.41  & 0.786 \\
\midrule
\multicolumn{5}{@{}l}{\textbf{Ours Post-trained Models (Student)}} \\
NAR-1B-2step-dmdr & 1.18  & 0.773  & 2.08 & 0.701  & 5.51  & 0.735 \\
NAR-3.5B-2step-dmdr & 1.29 & 0.793 & 1.31 & 0.735 & \textbf{4.72}  & 0.761 \\
AR-0.75B-2step-dmdr & 1.48 & 0.762  & 1.94 & 0.711 & 7.07  & 0.731 \\
AR-2.5B-2step-dmdr & 1.13 & 0.756  & 1.58 & 0.701  & 7.02 & 0.727 \\
\bottomrule
\end{tabular}
\end{table}

\begin{table}[t]
\centering
\captionsetup{type=table} 
\caption{Objective evaluation results on audio quality, naturalness, and efficiency of \ttsname{} on the Seed benchmark~\citep{anastassiou2024seed}. The results of other models are all evaluated by us. \textbf{Bold} indicates the best score. \underline{Underline} indicates the second-best score.}
\label{tab:seed_benchmark_mos}
\footnotesize
\begin{tabular}{@{}lcccccc@{}}
\toprule
\multirow{2}{*}{\textbf{Model}} & \multirow{2}{*}{\textbf{\#Params}} & \multicolumn{2}{@{}c}{\textbf{ZH}} & \multicolumn{2}{@{}c}{\textbf{EN}} & \multirow{2}{*}{\textbf{RTFx} $\uparrow$}\\
 & & \textbf{UTMOSv2} $\uparrow$ & \textbf{DNSMOS} $\uparrow$ & \textbf{UTMOSv2} $\uparrow$ & \textbf{DNSMOS} $\uparrow$ & \\
\midrule
GT & - & 3.01 & 3.21  & 2.80 & 3.07 & - \\
\midrule
\multicolumn{5}{@{}l}{\textbf{NAR Models}} \\
F5-TTS~\citep{chen2024f5tts} & 0.3B & 3.11 & 3.35  & 3.18 & 3.24 & 7.49\\
ZipVoice~\citep{zhu2025zipvoice} & 0.1B & 3.06  & 3.36  & 3.10 & 3.20 & 8.36 \\
\midrule
\multicolumn{5}{@{}l}{\textbf{AR Models}} \\
Qwen3-TTS~\citep{hu2026qwen3tts} & 1.7B &  3.19  & 3.40  & 3.30 & 3.30 & 0.89 \\
VoxCPM2~\citep{zhou2026voxcpm2}  & 2.0B & 2.68  & 3.26  &  2.83 & 3.09 & 2.50 \\
\midrule
\multicolumn{5}{@{}l}{\textbf{Ours Pretrained Models}} \\
NAR-1B-16step~\citep{xin2026audiodit} & 1.0B &  3.09  & 3.40  & 3.16 & 3.32  &  6.03 \\
NAR-3.5B-16step~\citep{xin2026audiodit}  & 3.5B  & 3.08 & 3.39  & 3.17 & 3.32 &  3.53 \\
AR-0.75B-16step & 0.75B & 3.05   & 3.36  & 3.14 & 3.32  & 2.03 \\
AR-2.5B-16step & 2.5B &  3.10  & 3.37  & 3.19 & 3.32  & 1.31 \\
\midrule
\multicolumn{5}{@{}l}{\textbf{Ours Reinforced Models (Teacher)}} \\
NAR-1B-NFT & 1.1B &  3.13  & 3.43  & 3.21 & 3.37  & 5.19 \\
NAR-3.5B-NFT  & 3.8B &  3.14 & 3.42 & 3.25 & 3.38 & 2.97  \\
AR-0.75B-NFT & 0.83B & 3.19  & 3.47  & 3.28 & 3.40 & 1.30 \\
AR-2.5B-NFT & 2.9B &  \underline{3.24}  & 3.48  & \underline{3.35} & 3.42 & 0.99  \\
\midrule
\multicolumn{5}{@{}l}{\textbf{Ours Post-trained Models (Student)}} \\
NAR-1B-2step-dmdr & 1.1B & 3.17  & \underline{3.51}  & 3.32 & 3.47  & \textbf{117.64} \\
NAR-3.5B-2step-dmdr  & 3.8B & 3.19  & \underline{3.51}  & 3.34 & \underline{3.48} & \underline{33.62}  \\
AR-0.75B-2step-dmdr & 0.83B & 3.20  & 3.46  & 3.30 & 3.40  & 14.26 \\
AR-2.5B-2step-dmdr & 2.9B & \textbf{3.37}  & \textbf{3.55}  & \textbf{3.54} & \textbf{3.52}  & 11.46 \\
\bottomrule
\end{tabular}
\end{table}

The evaluation results regarding robustness and cloning similarity are detailed in Table~\ref{tab:seed_benchmark_wer}, while the results for the remaining metrics are presented in Table~\ref{tab:seed_benchmark_mos}.
Throughout this section, the suffix ``dmdr'' denotes student models that have been jointly post-trained using both diffusionNFT and DMD.
It is important to clarify a specific caveat in Table~\ref{tab:seed_benchmark_mos}: when tabulating the parameter counts and measuring the RTFx values of the post-trained models, we evaluated them with the LoRA adapters dynamically attached rather than merged into the base weights.
This implementation detail inherently results in slightly higher parameter counts and marginally lower RTFx values compared to the raw pretrained models.
However, in practical deployment scenarios, merging the LoRA weights back into the frozen base model guarantees that the final parameter count and inference speed will be exactly identical to those of the base architecture.
Based on the empirical results, we draw the following conclusions:

\begin{enumerate}[leftmargin=*, nosep]
\item \textbf{Overall, models reinforced by diffusionNFT exhibit superior performance compared to their pretrained counterparts.}
Particularly, the NAR-3.5B-NFT model achieves a CER of $5.01\%$ on the ZH-Hard subset, below the lowest CER among the baselines in Table~\ref{tab:seed_benchmark_wer} (CosyVoice3.5, $5.71\%$). The score decreases to $4.72\%$ after distillation.
This demonstrates that diffusion TTS architectures can be enhanced using straightforward reward functions combined with RL.
Conversely, we observe that the speaker similarity (SIM) score is uniquely resistant to further improvement via diffusionNFT, likely because this metric has already reached a saturation threshold.
This minor stagnation is acceptable, considering that the baseline SIM scores of our models already outperform the vast majority of existing TTS systems.

\item \textbf{The post-trained student models preserve the majority of the teacher's generation quality while substantially improving inference efficiency.}
The distilled student models achieve a $7\times$ to $20\times$ acceleration in inference speed compared to the original pretrained models.
Notably, the absolute RTFx values of our large distilled models rival or even surpass systems possessing $10\times$ fewer parameters, such as the 0.1B parameter ZipVoice~\citep{zhu2025zipvoice}.
Furthermore, in terms of acoustic quality (DNSMOS) and naturalness (UTMOSv2), the distilled models generally match or outperform both the baseline and their own teacher models.
Most notably, the AR-2.5B-2step-dmdr model surpasses Qwen3-TTS~\citep{hu2026qwen3tts} across UTMOSv2 and DNSMOS on both ZH and EN, underscoring the efficacy of the proposed post-training framework.
This perceptual improvement is consistent with theory: the reverse KL-divergence objective intrinsic to DMD~\citep{zheng2025rCM, zhao2026causal} contracts the target probability mass toward high-density modes, trading stochastic diversity for generation quality.
Speaker similarity (SIM) decreases across all four students relative to their NFT counterparts, while CER and WER improve on some subsets and worsen on others.
However, we argue that this trade-off is favorable, as the retained SIM scores remain strongly competitive against leading baselines.

\item \textbf{Compared to NAR diffusion TTS, AR diffusion TTS exhibits slightly degraded robustness but higher naturalness.}
The AR models generally have higher CER or WER than the NAR models in our comparisons, although the 2.5B AR student achieves lower Seed-ZH CER than the 3.5B NAR student.
In contrast, the AR models achieve higher UTMOSv2 scores than their NAR counterparts, particularly after the exposure bias is alleviated via post-training (e.g., 3.37 for AR-2.5B-2step-dmdr vs. 3.19 for NAR-3.5B-2step-dmdr on Seed-ZH).
This observation aligns with prior theoretical analyses comparing AR and NAR paradigms in TTS~\citep{tan2021survey}, a dichotomy rooted in the distinct sequential generation mechanics of the two architectural families.
\end{enumerate}

In summary, our post-trained models achieve efficient, few-step inference while maintaining performance that is comparable—or frequently superior—to both the teacher models and prevailing baselines.
It is worth noting that the proposed unified framework is applicable to both NAR and AR diffusion TTS models, establishing its generality and practical value for the broader speech community.

\subsection{Ablation Studies}
We conduct comprehensive ablation studies to empirically analyze and validate the critical design choices integrated into \ttsname{}.
These studies are guided by three Research Questions (RQs):
\begin{itemize}[leftmargin=*, nosep]
    \item \textbf{RQ1}: What is the dominant determinant dictating the final generation performance of the distilled student model?
    \item \textbf{RQ2}: Is the duration reward proposed in Section~\ref{subsection:duration_reward} practically effective at preventing reward hacking in AR architectures?
    \item \textbf{RQ3}: What is the optimal distillation step count that achieves the best trade-off between generation quality and inference efficiency?
\end{itemize}

Consistent with our main evaluations, all ablation studies utilize the seed-ZH benchmark as the standard test set.
The 3.5B two-step DMDR quality scores in the teacher and step-count ablations use the corrected inference duration with prompt-based speaking-rate scaling. The other ablation scores are from the original runs.

\subsubsection{RQ1: Joint Training vs. Teacher Quality: The Determinant of Post-training}
\begin{table}[t]
\centering
\captionsetup{type=table} 
\caption{Objective evaluation results of the ablation experiment that studies the two features of the proposed post-training framework on the Seed-ZH benchmark~\citep{anastassiou2024seed}. Here ``DMD'' means the model is only trained by DMD without diffusionNFT, and ``pretrained'' means the teacher model is not reinforced by diffusionNFT. \textbf{Bold} indicates the best score.}
\label{tab:ablation_dmdr}
\begin{tabular}{@{}cccccc@{}}
\toprule
\textbf{Training}  & \textbf{Teacher} & \textbf{CER (\%)} $\downarrow$ & \textbf{SIM} $\uparrow$ & \textbf{UTMOSv2} $\uparrow$ & \textbf{DNSMOS} $\uparrow$ \\
\midrule
DMD & pretrained & 1.46 & 0.721 & 3.11 & 3.44 \\
DMD & reinforced & 1.30 & 0.778  & \textbf{3.20} & \textbf{3.51} \\
DMDR & pretrained & 1.41 & 0.753  & 3.12 & 3.47 \\
DMDR & reinforced & \textbf{1.29} & \textbf{0.793}  & 3.19 & \textbf{3.51} \\
\bottomrule
\end{tabular}
\end{table}

Our proposed post-training framework has two fundamental features: (1) utilizing models previously reinforced by diffusionNFT as teachers, and (2) jointly optimizing the student model with both DMD and diffusionNFT objectives.
In this study, we systematically investigate how each feature independently contributes to the final model's efficacy.
To this end, we train four NAR models by toggling these two features—specifically, switching between an NFT-reinforced teacher and a raw pretrained teacher, and alternating between joint DMDR training and DMD-only training.
The objective results of this ablation are detailed in Table~\ref{tab:ablation_dmdr}.

From the tabulated results, two conclusions emerge.
First, DMDR with an NFT-reinforced teacher achieves the lowest CER and highest SIM, and ties for the highest DNSMOS. DMD alone with the same teacher scores slightly higher on UTMOSv2 (3.20 vs. 3.19).
Second, and more importantly, the intrinsic quality of the teacher model serves as the primary determinant of the distilled model's upper bound.
This conclusion is supported by the observation that the `DMD-reinforced` configuration consistently outperforms the `DMDR-pretrained` configuration.
This finding indicates that providing a superior teacher (via prior RL optimization) is more impactful for a few-step student than applying RL during the distillation phase itself.

\begin{figure}[t]
    \centering
    \setlength{\belowcaptionskip}{-.5cm}
    \includegraphics[width=0.75\columnwidth]{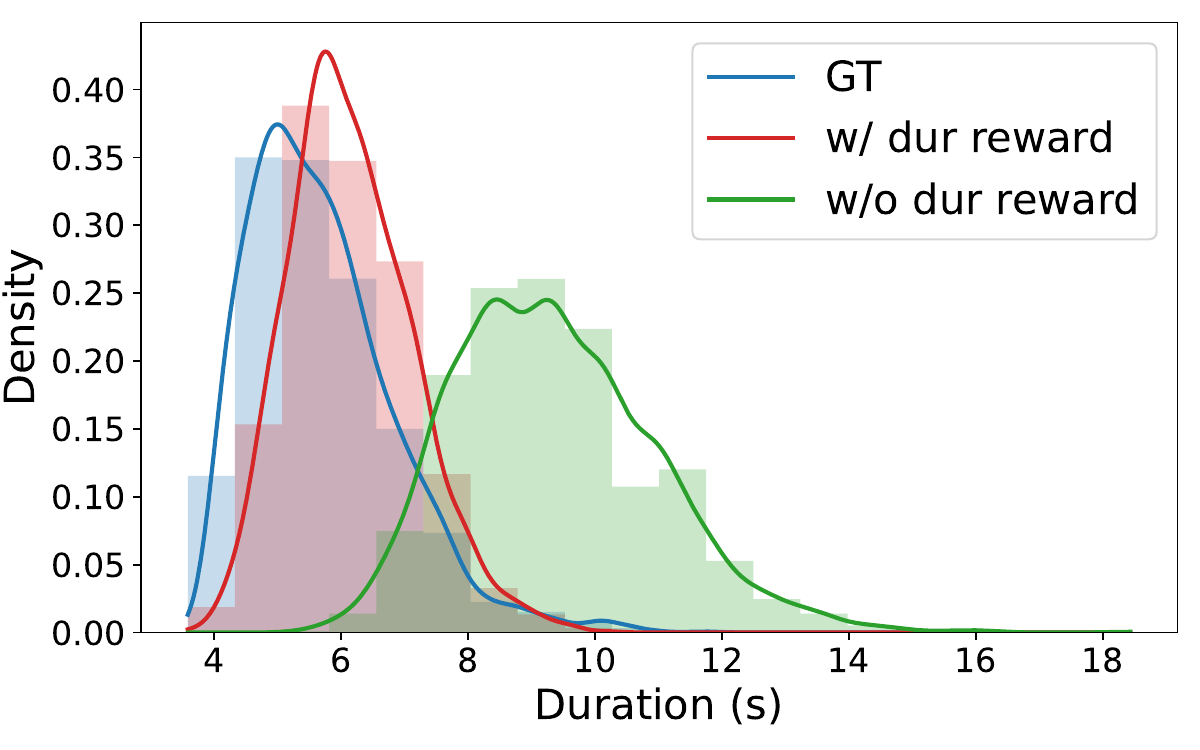}
    \caption{Distribution of ground-truth (GT) and generated utterance durations evaluated on the Seed-ZH benchmark~\citep{anastassiou2024seed}.
    The synthesized utterances are generated by two structurally identical AR models, optimized with and without the proposed duration reward.}
    \label{figure:ablation_duration_hist}
\end{figure}

\subsubsection{RQ2: Validating the Duration Reward}
Next, we validate the effectiveness of the targeted duration reward introduced in Section~\ref{subsection:duration_reward}.
To visualize its impact, we plot normalized density histograms, overlaid with Kernel Density Estimates (KDE), comparing the duration of ground-truth (GT) audio against the audio generated by our AR model trained with and without the duration reward.
The resulting distributions are illustrated in Fig.~\ref{figure:ablation_duration_hist}.
Without the duration reward, the AR model succumbs to reward hacking, producing elongated utterances whose duration distribution deviates markedly from the GT baseline.
Conversely, incorporating the duration reward pulls the generated distribution back into close alignment with the real speech statistics, demonstrating its effectiveness in stabilizing AR generation length.

\begin{table}[t]
\centering
\captionsetup{type=table} 
\caption{Objective evaluation results of NAR 3.5B models with different distillation steps. \textbf{Bold} indicates the best score.}
\label{tab:ablation_step}
\begin{tabular}{@{}cccccc@{}}
\toprule
\textbf{\#Steps} & \textbf{CER (\%)} $\downarrow$ & \textbf{SIM} $\uparrow$ & \textbf{UTMOSv2} $\uparrow$ & \textbf{DNSMOS} $\uparrow$ & \textbf{RTFx} $\uparrow$\\
\midrule
16 & \textbf{1.11} & \textbf{0.822} & 3.08 & 3.39 & 3.53\\
\midrule
4 & 1.30 & 0.770  & \textbf{3.29} & 3.50 & 17.77 \\
2 & 1.29 & 0.793  & 3.19 & \textbf{3.51} & 33.62\\
1 & 1.16 & 0.704  & 3.20 & 3.42 & \textbf{62.79} \\
\bottomrule
\end{tabular}
\end{table}

\subsubsection{RQ3: Comparing Different Distillation Steps}
In few-step distillation, selecting the number of generation steps requires a careful trade-off.
While reducing the step count improves inference efficiency, it also restricts the generative capacity of the model, potentially inducing degradation.
In this study, we train multiple student models using the proposed post-training framework, varying only the target distillation steps, and compare their resulting performance.
The objective results are summarized in Table~\ref{tab:ablation_step}.

Reducing the step count from 4 to 2 increases RTFx by approximately $1.9\times$. The 2-step model achieves similar CER (1.29\% vs. 1.30\%), higher SIM (0.793 vs. 0.770), and a slightly higher DNSMOS (3.51 vs. 3.50), while its UTMOSv2 drops from 3.29 to 3.19.
A manual auditory inspection further confirms that the 2-step samples exhibit no perceptible artifacts and are on par with the 4-step model.
We therefore adopt 2 steps as our default configuration for its balance of generation quality and inference speed.
Pushing the step count to 1, however, leads to a clear breakdown.
The 1-step model scores 3.20 on UTMOSv2 and 3.42 on DNSMOS, both slightly above the 16-step NAR-3.5B baseline (3.08 and 3.39). Its speaker similarity drops from 0.793 at 2 steps to 0.704, and the audio exhibits severe audible artifacts.
This discrepancy indicates that current objective audio metrics are insufficient for capturing fine-grained perceptual quality, particularly in the extreme low-step regime where models may learn to inflate the metric scores without producing naturally pleasing audio.
We believe this gap can be bridged in future work by integrating artifact-aware reward signals into the RL framework.

\section{Conclusion and Future Work}
\ttsname{} combines distribution matching distillation and diffusionNFT to post-train AR and NAR diffusion TTS models without paired target speech.
For AR models, we use Self-Forcing to mitigate exposure bias and a duration reward to discourage overlong speech.
The two-step students run 7$\times$ to 20$\times$ faster than their pretrained counterparts.
In our teacher ablation, reinforcing the teacher before distillation yielded larger gains than adding RL during distillation.

The one-step model produced audible artifacts and had lower speaker similarity than the two-step model, despite scoring slightly above the 16-step pretrained baseline on UTMOSv2 and DNSMOS.

\paragraph{Future Work}
Future work includes developing artifact-aware rewards to improve perceptual quality in one-step synthesis and exploring on-policy distillation for multi-reward optimization.

\section{Contributor}
\subsection*{Core Contributors}
Detai Xin, Chengzuo Yang

\subsection*{Tech Leads}
Chen Huang, Guoqiao Yu, Guanglu Wan, Xunliang Cai

\subsection*{Contributors}
Changhe Song, Chushu Zhou, Disong Wang, Fengjiao Chen, Fengyu Yang, Hui Yang, Jun Wang, Qian Yang, Quanxiu Wang, Rumei Li, Shuaiqi Chen, Shujie Hu, Xu Xiang, Yaqin Huang, Yi Chen, Yingying Wu, Yiqi Chen, Zheng Zhang, Zhipeng Li, Zhiqing Hong

\bibliographystyle{unsrtnat}
\bibliography{ref}



\end{document}